\documentclass[dvipsnames]{article}
\usepackage{lmodern}
\usepackage{adjustbox}
\usepackage{amssymb}
\usepackage{amsthm}
\usepackage{amsmath}
\usepackage{authblk}
\usepackage{blkarray}
\usepackage{booktabs}
\usepackage{bm}
\usepackage{calc}
\usepackage{caption}
\usepackage{cases}
\usepackage{centernot}
\usepackage[utf8]{inputenc}
\usepackage{dcolumn}
\usepackage{float}
\usepackage[margin=1in]{geometry}
\usepackage{graphicx}
\usepackage{listings}
\usepackage{lipsum}
\usepackage{makecell}
\usepackage{mathtools}
\usepackage{multicol}
\usepackage[numbers]{natbib}
\usepackage{pifont}

\usepackage{setspace}
\usepackage{soul}
\usepackage{subcaption}
\usepackage{tabularx}
\usepackage{tgpagella}
\usepackage{tikz}
\usetikzlibrary{arrows.meta,fit,calc,backgrounds}
    \usetikzlibrary{positioning,arrows.meta,shapes.geometric,fit,calc}
\usepackage{tikzsymbols}
\usepackage{tkz-graph}
\usepackage{verbatim}
\usepackage{xcolor}
\usepackage{xfrac}
\usepackage{lineno}
    \nolinenumbers
\usepackage[style=english]{csquotes}
    \MakeOuterQuote{"}
\usepackage[colorlinks=true, linkcolor=blue, citecolor=blue, urlcolor=blue]{hyperref}

\input{Fig/ExampleFigs.tex}

\newtheorem{theorem}{Theorem}[section]

\newtheorem{proposition}[theorem]{Proposition}

\theoremstyle{definition}

\newtheorem{definition}[theorem]{Definition}

\newtheorem{example}[theorem]{Example}

\newcommand{\R}{\mathbb{R}}

\DeclareMathOperator{\dom}{dom}

\title{A cooperative game-theoretic model of social norms}
\author{James Branca\thanks{jeb24@fsu.edu} \, \& Bryce Morsky\thanks{bmorsky@fsu.edu}}
\affil{Department of Mathematics, Florida State University, Tallahassee, FL, USA}
\date{\today}

\begin{document}

\maketitle

\begin{abstract}
Social norms have been modeled with non-cooperative and evolutionary game theory, which do not consider coalitions of players. Yet coalitions are integral to social situations such as surplus division, voting, and bargaining. Cooperative game theory provides a framework to analyze situations of this nature, which we use to build a theory of social norms that govern the behavior of players. We propose that social norms are individuals' beliefs that govern the acceptable allocations that players in a given coalition can receive. The theory encompasses several types of norms, including prescriptive, universal, role, and moral. Further, it can model the erosion of norms through players' observations of the coalition formation process. Within this framework, we show how social norms can restrict, expand, or lead to strictly different stable allocations depending on the nature of players' beliefs and the game they face.
\end{abstract}
{\textbf{Keywords: coalition formation, cooperative game theory, normative beliefs, social norms, social norm erosion}}

\section{Introduction}\label{sec:Intro}
Social norms, the informal rules of society \citep{Bicchieri06}, govern human behavior in various ways and are a fundamental mechanism in shaping human behavior and, in particular, promoting coordination and cooperation \citep{Cialdini90, Fehr04, Ostrom00}. Descriptive norms concern what individuals do, while prescriptive norms concern what individuals ought to do \citep{PresDescNorm}. Conformity to a descriptive norm is contingent on empirical expectations \citep{Bicchieri25}, whereas an individual's adherence to a prescriptive norm may be motivated by their personal normative beliefs or normative expectations \citep{Bicchieri17}. Prescriptive norms may also be ``empirically validated'' \citep{MorskyNorms}, i.e.,\ contingent on observations. For instance, when waiting to board a train, an individual might have the descriptive norm that passengers do not wait for others to exit before entering, but the prescriptive norm that passengers ought to wait for others to exit before entering.

There are several approaches to mathematically modeling social norms \citep{Gavrilets24, Gavrilets26Book, Sontuoso24}. A principal framework is non-cooperative game theory \cite{Bicchieri06, Bicchieri20, Binmore10, Helbing10, Okuno95}, which models norm holders as rational actors aiming to maximize their payoffs from a game. These models make various assumptions regarding the accuracy of beliefs, rationality, and other salient factors, and many employ evolutionary game theory to model dynamic processes \citep{Young15}. An example comes from Binmore  \citep{Binmore10} in which norms resolve coordination dilemmas by selecting a Nash equilibrium from a set of alternatives \citep{Paternotte13}. Selection arises from repeated interactions between players who adapt their behavior over time, converging on a stable norm. Although players possess common knowledge regarding their social environment, it plays a secondary role to the adaptive process itself. Consequently, social norms are largely interchangeable with social conventions: both correspond to stable equilibria emerging from repeated coordination.

The distinction between social norms and conventions lies in how equilibria are determined, either as a result of conflict in a mixed-motive game or equilibrium selection in a coordination game (Figure~\ref{fig:norms&conventions}). A social norm transforms a mixed-motive game into one of coordination by transforming the payoffs \citep{Bicchieri06}. Norm compliance depends not only on material payoffs but also empirical expectations about what others will do and normative expectations regarding what others believe ought to be done. As a result, beliefs become the primary mechanism through which social norms are established and maintained.

\begin{figure}
\centering
\begin{tikzpicture}
    \def\w{1.5}
    \def\h{1.25}
    \def\labelsep{1.0}
    \draw (0,0) rectangle (2*\w,2*\h);
    \draw (\w,0) -- (\w,2*\h);
    \draw (0,\h) -- (2*\w,\h);
    \node at (.5*\w,2*\h+0.25) {Cooperate};
    \node at (1.5*\w,2*\h+0.3) {Defect};
    \node at (-1,1.5*\h) {Cooperate};
    \node at (-1,.5*\h) {Defect};
    \node[font=\bfseries] at (\w,2*\h+\labelsep) {Other};
    \node[font=\bfseries] at (-2.5,\h) {Self};
    \node at (.5*\w,1.5*\h) {$3,3$};
    \node at (1.5*\w,1.5*\h) {$0,4$};
    \node at (.5*\w,.5*\h) {$4,0$};
    \node at (1.5*\w,.5*\h) {$1,1$};
\end{tikzpicture}\hspace{1cm}
\begin{tikzpicture}
    \def\w{1.5}
    \def\h{1.25}
    \def\labelsep{2.0}
    \draw (0,0) rectangle (2*\w,2*\h);
    \draw (\w,0) -- (\w,2*\h);
    \draw (0,\h) -- (2*\w,\h);
    \node at (.5*\w,2*\h+0.25) {Golf};
    \node at (1.5*\w,2*\h+0.25) {Opera};
    \node at (-0.45*\w,1.5*\h) {Golf};
    \node at (-0.45*\w,.5*\h) {Opera};
    \node[font=\bfseries] at (\w,2*\h+0.5*\labelsep) {Other};
    \node[font=\bfseries] at (-1.75,\h) {Self};
    \node at (.5*\w,1.5*\h) {$1,2$};
    \node at (1.5*\w,1.5*\h) {$0,0$};
    \node at (.5*\w,.5*\h) {$0,0$};
    \node at (1.5*\w,.5*\h) {$2,1$};
\end{tikzpicture}
    \caption{The left payoff matrix is from a mixed-motive game, the Prisoner's Dilemma. By altering payoffs, a social norm destabilizes the Nash equilibrium (Defect, Defect) with the goal of promoting cooperation. The right payoff matrix is from a representative coordination game, Golf-Opera \citep{Bicchieri06}. It has two Nash equilibria, (Golf, Golf) and (Opera, Opera), and a convention selects one over the other.}
    \label{fig:norms&conventions}
\end{figure}

Rather than viewing norms as selectors of equilibria, Gintis \citep{Gintis2010} argues that they serve as a choreographer of social interaction, providing commonly understood rules that organize individual behavior toward collectively beneficial outcomes. Norms function as a mechanism for implementing correlated equilibria by coordinating players' actions through pure strategy recommendations. If the expected payoffs for following the recommendations are greater than deviating from them, the beneficial outcome is realized. Morsky \& Ak\c{c}ay extend this schema to an evolutionary process, showing how such norms can emerge \citep{MorskyNorms}.


Non-cooperative frameworks implicitly assume that players cannot (or will not) make enforceable agreements on how everyone must behave. As such, literature regarding social norms have yet to widely adopt cooperative game theory as a modeling framework. Yet, social norms can enforce agreements on behavior through social punishment \citep{SocialPunishment_Lerget}. Cooperative game theory provides the tools to understand enforcement through bargaining and threats of alternative coalition formation, and there is a large body of literature empirically verifying various aspects of it \cite{exp:3-BoltonEtAl, ExperimentalShapleyFair, exp:1-KalischEtAl, exp:2-MurnighanRoth, Yan16}. We thus propose a cooperative game theoretical framework in which social norms enforce agreements that allow coalition formation.

The paper proceeds in the following way. Section~\ref{sec:Model} establishes the general cooperative game-theoretic framework for social norms. Section~\ref{sec:Results} consists of three main parts. The first establishes some general results on when the norm-core and original core coincide in \ref{subsec: general}. The second illustrates what norms lead to restriction, expansion, or different stable allocations by considering many examples in two and three player games in \ref{subsec: univ}--\ref{sec:non-univeral_moral_norms}. The third outlines the course of action the players may take when beliefs are violated in \ref{sec:norm_dissonance}. 
We conclude with a discussion of our results in Section~\ref{sec:Discussion}.

\section{The Model}\label{sec:Model}
We consider a cooperative game in which each coalition of players is assigned a value or, more generally, a set of feasible allocations. Players have beliefs about the allocations they should receive in coalitions they belong to, as well as beliefs about the allocations other players should receive in those coalitions. Additionally, players have beliefs about the allocations other players should receive in coalitions to which they do not belong. In each case, the belief concerns what ought to happen and is thus prescriptive. For instance, believing that another player ought to receive at least half of a surplus is distinct from expecting them to receive it. We take these personal normative beliefs and their enforceability as given.

We use the following notation throughout. The set of players is denoted $N = \{1,\ldots,n\}$, a coalition of players is $S \subseteq N$, and $v$ is the characteristic function of a transferable utility (TU) game. For convenience, given $x \in \mathbb{R}^N$ with $x = (x_1,\ldots,x_n)$, we denote $x(S)=\sum_{i \in S}x_i$. See Appendix~\ref{app:cooperative_game_theory} for further mathematical preliminaries on cooperative game theory.

\begin{definition}\label{def:belief}
    Let $i \in N$ and $j \in S \subseteq N$. We denote by $b^i_j(S) \subseteq \mathbb{R}$ the set of allocations to player $j$ in coalition $S$ that player $i$ \emph{believes} are acceptable. We require that each acceptable allocation to player $j$ be consistent with the individual rationality of all members of $S$. Thus,
    \[
    b^i_j(S) \subseteq 
    \left[v(j), v(S) - \sum_{k \in S\setminus\{j\}}v(k)\right].
    \]
    We say that a belief is \emph{unrestricted} if it is the entire interval on the right. When $v$ is $(0,1)$-normalized, we can simply write $b^i_j(S) \subseteq [0,v(S)]$. The set of allocations to player $j$ that are acceptable to all members of $S$ is denoted by
    \[
    B_j(S) := \bigcap_{i \in S} b^i_j(S),
    \]
    which may be empty if members of $S$ hold incompatible beliefs.
\end{definition}

The collection of all $b_j^i(S)$ for a game can model both prosocial and antisocial norms along with fairness, selfishness, and social hierarchies. For instance, if player $i$ believes that all members of a coalition should be treated equally, then $b^i_j(S)=v(S)/|S|$ for all $j \in S$. Conversely, a player with a norm of selfishness may believe they are entitled to a greater allocation than other members of the coalition. More generally, social hierarchies can be represented through beliefs that prescribe different entitlements according to the roles or social standing of players within a coalition. Players may hold conflicting norms, and even those who share similar normative principles may disagree about how they should be applied. Such heterogeneity is consistent with observed differences in social values, which have diverged globally in recent decades \cite{Jackson24}. We initially assume that beliefs are public information and that an allocation is admissible to a coalition only if it satisfies the beliefs of every player in the same coalition. This is a substantive assumption regarding the enforceability of beliefs, rather than a consequence of cooperative game theory. Moreover, we assume that players may hold beliefs concerning coalitions to which they do not belong. However, the allocations that are acceptable with respect to beliefs for a given coalition may only be enforced by the members of that coalition.

As elaborated in the results, beliefs may induce a non-transferable utility (NTU) game $V$ or a transferable utility (TU) game $v$. In the latter case, we consider the NTU game $V$ corresponding to $v$, where $V(S) = \{x\in\mathbb{R}^{S} : x(S)\leq v(S), \: x_j \geq v(j) \text{ for all } j \in S\}$. These conditions allow for players to freely dispose of utility relative to individual rationality. In order for the game to respect the beliefs, we must consider a new NTU game.

\begin{definition}
    Given a TU game $v$ and beliefs $b = \{b_j^i(S)\}$, the \emph{belief-constrained game} $V_b$ is defined, for each nonempty $S\subseteq N$, by
    \[
    V_b(S) = \{x \in \mathbb{R}^{S} : x(S) \leq v(S) \: \text{and} \:  x_j \in B_j(S) \: \text{for all} \: j \in S\}.
    \]
    $V_b(S) \subseteq V(S)$ and thus the admissible allocations are restricted by player beliefs.
\end{definition}

While $V(S)$ is typically assumed to be comprehensive, it need not be the case for $V_b(S)$. This can happen if beliefs impose minimum requirements for a player or are not subintervals. Despite this, the concept of allocations blocking other allocations is still well defined. Analogous to the standard definition of the core of an NTU game $C(V)$, we can modify the definition to account for the belief-constrained game $V_b$.

\begin{definition}\label{def: norm core}
    The \emph{norm-core} of a TU game $v$ given beliefs $b$ is the core of $V_b$, denoted $C_b(v) := C(V_b)$. An allocation belongs to the norm-core if and only if it is admissible to the grand coalition and is not blocked by a deviation. We can write
    \[
    C_b(v) = \{x \in V_b(N) : \text{for each } \varnothing \neq S \subseteq N, \nexists y \in V_b(S) \: \text{such that} \: y_i > x_i \: \text{for all} \: i \in S\}.
    \]
\end{definition}

The norm-core $C_b(v)$ simply extends the definition of the core of an NTU game $C(V)$ to account for beliefs of players. While blocking allocations that determine $C(V)$ are governed solely by $V(S)$ for each $S \subseteq N$, the blocking allocations that determine $C_b(v)$ are also governed by the beliefs players have about each member in each coalition. For instance, an allocation $y \in V(S)$ may block an allocation $x \in V(N)$ from being contained in $C(V)$ but may be incompatible with the beliefs of players $y \notin V_b(S)$. If $x \in V_b(N)$ is compatible with the beliefs of the players, then it may be stable under these beliefs and $x \in C_b(v)$. Additionally, if an allocation is already stable $x \in C(V)$, then beliefs of players may remove it as a possibility and $x \notin C_b(v)$. The mechanism of how allocations become stabilized or destabilized under beliefs is central to this model; to do so clearly, we analyze examples in which the beliefs of players obey varying levels of agreement.

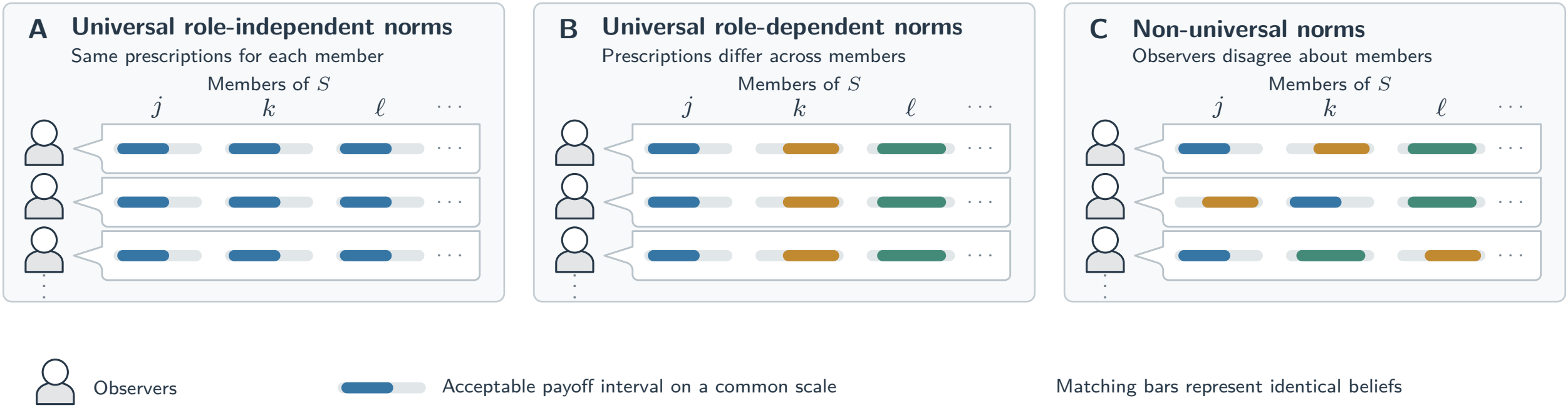
\begin{figure}[htbp]
    \centering
    \begingroup
    \definecolor{normink}{HTML}{263747}
    \definecolor{normline}{HTML}{B9C3CA}
    \definecolor{normtrack}{HTML}{E1E6E9}
    \definecolor{normblue}{HTML}{3676A5}
    \definecolor{normgold}{HTML}{C18A31}
    \definecolor{normgreen}{HTML}{438A78}

    \resizebox{\linewidth}{!}{%
    \begin{tikzpicture}[x=0.94cm,y=-0.94cm,
        font=\sffamily\small, text=normink,
        line cap=round,line join=round]

        \newcommand{\normperson}[2]{%
            \begin{scope}[shift={(#1,#2)}]
                \draw[draw=normink,fill=normink!13,line width=0.7pt]
                    (-0.25,0.22) -- (-0.25,0.10)
                    .. controls (-0.25,-0.13) and (0.25,-0.13)
                    .. (0.25,0.10) -- (0.25,0.22) -- cycle;
                \draw[draw=normink,fill=white,line width=0.7pt]
                    (0,-0.21) circle (0.17);
            \end{scope}%
        }

        \newcommand{\norminterval}[3]{%
            \begin{scope}[shift={(#1,#2)}]
                \draw[normtrack,line width=4pt] (-0.52,0)--(0.52,0);
                \ifcase#3\relax
                    \draw[normblue,line width=4pt] (-0.47,0)--(0.08,0);
                \or
                    \draw[normgold,line width=4pt] (-0.15,0)--(0.46,0);
                \or
                    \draw[normgreen,line width=4pt] (-0.38,0)--(0.40,0);
                \fi
            \end{scope}%
        }

        \newcommand{\normrow}[4]{%
            \normperson{0.55}{#1}
            \begin{scope}[shift={(0,#1)}]
                \draw[fill=white,draw=normline,line width=0.65pt]
                    (1.33,-0.33) -- (6.42,-0.33)
                    [rounded corners=2pt] -- (6.42,0.33)
                    -- (1.33,0.33) -- (1.33,0.12)
                    [sharp corners] -- (0.95,0) -- (1.33,-0.12)
                    -- cycle;
            \end{scope}

            \norminterval{2.08}{#1}{#2}
            \norminterval{3.58}{#1}{#3}
            \norminterval{5.08}{#1}{#4}

            \node[font=\sffamily\scriptsize,text=normink!65]
                at (6.04,#1) {$\cdots$};
        }

        \newcommand{\normpanel}[3]{%
            \draw[rounded corners=3pt,draw=normline!85,
                fill=normtrack!23,line width=0.6pt]
                (0,0) rectangle (6.75,4.02);

            \node[anchor=west,font=\sffamily\bfseries]
                at (0.20,0.34) {#1};
            \node[anchor=west,font=\sffamily\bfseries\small]
                at (0.78,0.34) {#2};
            \node[anchor=west,font=\sffamily\scriptsize]
                at (0.78,0.73) {#3};

            \node[font=\sffamily\scriptsize]
                at (3.58,1.08) {Members of $S$};

            \node at (2.08,1.40) {$j$};
            \node at (3.58,1.40) {$k$};
            \node at (5.08,1.40) {$\ell$};
            \node[font=\sffamily\scriptsize,text=normink!65]
                at (6.04,1.40) {$\cdots$};

            \node[text=normink!65]
                at (0.55,3.70) {$\vdots$};
        }

        \begin{scope}
            \normpanel{A}{Universal role-independent norms}{Same prescriptions for each member}
            \normrow{1.96}{0}{0}{0}
            \normrow{2.68}{0}{0}{0}
            \normrow{3.40}{0}{0}{0}
        \end{scope}

        \begin{scope}[shift={(7.15,0)}]
            \normpanel{B}{Universal role-dependent norms}{Prescriptions differ across members}
            \normrow{1.96}{0}{1}{2}
            \normrow{2.68}{0}{1}{2}
            \normrow{3.40}{0}{1}{2}
        \end{scope}

        \begin{scope}[shift={(14.30,0)}]
            \normpanel{C}{Non-universal norms}{Observers disagree about members}
            \normrow{1.96}{0}{1}{2}
            \normrow{2.68}{1}{0}{2}
            \normrow{3.40}{0}{2}{1}
        \end{scope}

        \normperson{0.70}{5.18}
        \node[anchor=west,font=\sffamily\scriptsize]
            at (1.08,5.18) {Observers};

        \norminterval{5.10}{5.18}{0}
        \node[anchor=west,font=\sffamily\scriptsize]
            at (5.78,5.18)
            {Acceptable payoff interval on a common scale};

        \node[anchor=west,font=\sffamily\scriptsize]
            at (14.05,5.18)
            {Matching bars represent identical beliefs};

    \end{tikzpicture}%
    }
    \endgroup
    \caption{An illustration of three social norm concepts, observers are the players $i \in N$ that may or may not be a member of $S$. Panel A represents that every observer of coalition $S$ agrees on the acceptable allocations that every member of $S$ ought to receive and those acceptable allocations are the same for every member of $S$. Panel B represents that every observer of coalition $S$ agrees on the acceptable allocations that every member of $S$ ought to receive and those acceptable allocations may differ among members of $S$. Panel C represents that every observer of coalition $S$ need not agree on the acceptable allocations for members of $S$.}
    \label{fig:norm_cartoon}
\end{figure}

We distinguish between agreement among players regarding the allocation of a particular coalition member and agreement concerning how different members of a coalition should be treated, summarized in Figure \ref{fig:norm_cartoon}. We say that beliefs are \emph{universal} if $b_j^i(S)=b_j^k(S)$ for all $i,k\in N$ and $j\in S\subseteq N$. We say that beliefs are \emph{role-independent} if $b_j^i(S)=b_k^i(S)$ for all $i\in N$ and $j,k\in S\subseteq N$. The first condition requires all players to agree on what a given player ought to receive, while the second requires each player to prescribe the same set of acceptable allocations to every member of a given coalition. Neither condition requires beliefs to remain unchanged when the coalition changes. We use the terms \emph{non-universal} and \emph{role-dependent} to indicate that the corresponding condition fails for at least one coalition. Additionally, since we often discuss $(0,1)$-normalized games, we omit $b^i_j(S)$ whenever $|S| = 1$.


\section{Results}\label{sec:Results}
\subsection{Correspondences between the core and norm-core}\label{subsec: general}

We first observe that restricting the allocations available to coalitions preserves every allocation in the original core that remains admissible. Greco et al.\ \citep[Proposition~4.11]{GrecoEtAl10} establish the corresponding inclusion for games with mixed-integer linear constraints. The argument also applies when the restrictions depend on the coalition.

\begin{proposition}\label{prop: intersection of core and norm core}
    Let $v$ be a TU game and $V_b$ the corresponding belief-constrained game. Then 
    \[
    C(v) \cap C_b(v) = C(v) \cap V_b(N)
    \]
\end{proposition}
\begin{proof}
    Let $x \in C(v) \cap V_b(N)$. By definition of $C(v)$, there is no $S \subseteq N$ such that $y \in V(S)$ blocks $x$. Since $V_b(S) \subseteq V(S)$, there is still no $y \in V_b(S)$ such that $y$ blocks $x$. Therefore, $x \in C_b(v)$ and we have $C(v) \cap V_b(N) \subseteq C_b(v) \cap C(v)$.

    Conversely, let $x \in C(v) \cap C_b(v)$. By definition of $C_b(v)$, it follows $x \in V_b(N)$ and we have $C(v) \cap C_b(v) \subseteq C(v) \cap V_b(N)$.
\end{proof}

In other words, the allocations in the core of the original TU game will be in the core of the corresponding belief constrained NTU game if they satisfy the beliefs regarding the grand coalition. It follows immediately that $C(v) \subseteq C_b(v)$ if and only if $C(v) \subseteq V_b(N)$. In particular, if $C(v)\cap V_b(N)\neq\varnothing$, then $C_b(v)\neq\varnothing$. For the two cores to coincide, every allocation in $C(v)$ must remain admissible and every allocation in $V_b(N)\setminus C(v)$ must remain blocked. These two conditions are also sufficient.

\begin{proposition}\label{prop:belief_core_subset}
    Let $b$ and $\Tilde{b}$ be collections of beliefs. If $V_b(N) = V_{\Tilde{b}}(N)$ and $B_j(S) \subseteq \Tilde{B}_j(S)$ for every proper coalition $S$ and every $j \in S$ then $C_{\Tilde{b}}(v) \subseteq C_b(v)$.
\end{proposition}
\begin{proof}
    For every nonempty proper coalition $S$, the inclusions $B_j(S)\subseteq\tilde B_j(S)$ for $j\in S$ imply $V_b(S)\subseteq V_{\tilde b}(S)$. Since $V_b(N)=V_{\tilde b}(N)$, an allocation in $C_{\tilde b}(v)$ remains admissible and any deviation blocking it under $b$ would also block it under $\tilde b$.
\end{proof}

\begin{theorem}\label{thm:three_convex}
    Let $v$ be a three-player $(0,1)$-normalized convex game 
    and suppose all individual beliefs are nonempty. If beliefs 
    concerning the grand coalition are unrestricted and all 
    aggregate beliefs concerning two-player coalitions are closed, 
    then $C_b(v)=C(v)$ if and only if
    \[
        b_j^i(S)=[0,v(S)]
    \]
    for every $S\subseteq N$ with $|S|=2$ and $i,j\in S$.
\end{theorem}

\begin{proof}
    Since beliefs concerning the grand coalition are unrestricted, we have $C(v)\subseteq C_b(v)\subseteq I(v)$. If $b_j^i(S)=[0,v(S)]$ for all pairs $S$ and $i,j\in S$, then $B_j(S)=[0,v(S)]$ for each $j\in S$, irrespective of the beliefs of the remaining player. Thus, every imputation outside $C(v)$ remains blocked under $V_b$, and hence $C_b(v)=C(v)$.

    Conversely, suppose $b^i_j(S)\subsetneq[0,v(S)]$ for some pair $S$ and $i,j\in S$. Without loss of generality, $b_1^i(12)\subsetneq [0,v(12)]$ for some $i\in\{1,2\}$. Hence $B_1(12)\subsetneq [0,v(12)]$. We must have $v(12)>0$, since otherwise every nonempty belief concerning this pair would equal $\{0\}$. Since $B_1(12)$ is closed, its complement in $[0,v(12)]$ contains an interval of positive length. Thus there exist $0\leq r<s\leq v(12)$ such that
    \[
    (r,s)\cap B_1(12)=\varnothing.
    \]
    Consider the imputation
    \[
    x=(r,v(12)-s,1-v(12)+s-r).
    \]
    Since $x(12)=v(12)-(s-r)<v(12)$, we have $x\notin C(v)$. Convexity gives both $v(12)+v(13)\leq1$ and $v(12)+v(23)\leq1$. Consequently,
    \[
    x(13)=1-v(12)+s\geq v(13), \qquad
    x(23)=1-r\geq 1-v(12)\geq v(23).
    \]
    Thus, the only coalition that can block $x$ in the original game is $\{1,2\}$. If $y\in V_b(12)$ blocks $x$, then it must be the case that $y_1 > r$ and $y_2 > v(12)-s$. Since $y_1 + y_2 \leq v(12)$, we rearrange to obtain
    \[
    r<y_1\leq v(12)-y_2<s,
    \]
    contradicting $y_1\in B_1(12)$. Hence $x\in C_b(v)\setminus C(v)$, and therefore $C(v)\subsetneq C_b(v)$.
\end{proof}

It is straightforward to show that if beliefs are unrestricted then the original core and norm-core are the same. Showing that if the original core and norm-core are the same then the beliefs must be unrestricted is not as clear. Taking the beliefs of a proper coalition, in this case $\{1,2\}$, to be restricted allows us to find an imputation that is contained in the norm-core but not in the original core. 

\begin{theorem}\label{thm:three_superadditive}
    Let $v$ be a three-player $(0,1)$-normalized superadditive 
    game. The following statements are equivalent.
    \begin{enumerate}
        \item $v$ is convex.
        \item For every collection of nonempty individual beliefs 
        $b$ such that beliefs concerning the grand coalition are 
        unrestricted and aggregate beliefs concerning two-player 
        coalitions are closed, $C_b(v)=C(v)$ if and only if
        \[
            b_j^i(S)=[0,v(S)]
        \]
        for every $S\subseteq N$ with $|S|=2$ and $i,j\in S$.
    \end{enumerate}
\end{theorem}

\begin{proof}
    \noindent $(1)\Rightarrow(2):$ This follows immediately 
    from Theorem~\ref{thm:three_convex}.

    \noindent $(2)\Rightarrow(1):$ We proceed by contraposition. Suppose $v$ is not convex. Superadditivity gives the convexity inequality for disjoint coalitions, and equality holds for nested coalitions. With three players, the only remaining case consists of two distinct pairs. Since singleton values are zero, we may assume, without loss of generality, $v(12)+v(13)>1$. Let all beliefs be unrestricted except $b_2^1(12)=[0,a]$, where
    \[
        1-v(13)<a<v(12).
    \]
    Since player 1 belongs to $\{1,2\}$, we have $B_2(12)=[0,a]$. Let $x\in I(v)\setminus C(v)$. If neither $\{1,3\}$ nor $\{2,3\}$ blocks $x$, then
    \[
    x(12)<v(12), \qquad x_2\leq 1-v(13)<a.
    \]
    Consequently, $(x_1+\varepsilon,x_2+\varepsilon)\in V_b(12)$ for sufficiently small $\varepsilon>0$, and thus $\{1,2\}$ blocks $x$. Since beliefs concerning the other coalitions are unrestricted, every allocation in $I(v)\setminus C(v)$ remains blocked. Therefore, $C_b(v)=C(v)$ despite the restriction on $b_2^1(12)$, contradicting (2).
\end{proof}
From Theorems~\ref{thm:three_convex} and ~\ref{thm:three_superadditive} we see that if $v$ is superadditive but not convex, we can choose beliefs such that they are not all unrestricted but still have $C_b(v) = C(v)$. Consider the three-player $(0,1)$-normalized game with $v(S) = 3/5$ whenever $|S|=2$. This game is superadditive but not convex, since $v(12) + v(13) = 6/5 > 1$. Direct calculation shows 
\[
C(v) = \left\{ x \in I(v) : x_i \leq \frac25 \text{ for all } i \in N \right\}.
\]
Suppose that all beliefs are unrestricted except $B_1(12) = B_2(12) = [0,1/2]$. Since the grand coalition is unrestricted $C(v) \subseteq C_b(v)$. Additionally, since $V_b(12) = \{y \in [0,1/2]^2 : y_1 + y_2 \leq 3/5\}$, allocations in the norm-core are unblocked by allocations in $V_b(12)$ if and only if $x_1 \geq 1/2$ or $x_2 \geq 1/2$ or $x_1 + x_2 \geq 3/5$. Since $x_1 + x_2 = 1-x_3$ the third condition is $x_3 \leq 2/5$. Thus, $C_b(v) = C(v)$.

\subsection{Universal role-independent norms}\label{subsec: univ} 


We first consider the case of universal role-independent norms where all players have the same beliefs for every player in a given coalition. Mathematically, we say $b_j^i(S)=b_j^k(S)$ for all $i,k\in N$ and $j\in S\subseteq N$ and equivalently, $B_j(S)=b_j^i(S)$ for any $i\in N$. While assuming all players agree on the allocations player $j$ ought to receive in coalition $S$ is quite restrictive, it allows us to examine how beliefs affect the game before considering disagreement among players. While every player holds the same beliefs about player $j$ in coalition $S$, i.e. $B_j(S) = B_k(S)$ for all $j,k \in S$, it need not be the case that player $j$ ought to receive the same payoff in every coalition in which $j$ belongs. In other words, if $S,T \subseteq N$ we have $B_j(S) \neq B_j(T)$ in general.

\UniversalRoleIndependent

\begin{example}\label{ex:univ_role-indep_2player}
Consider the simple example where $N = \{1,2\}$ and $v$ is $(0,1)$-normalized. The original core is $C(v)=I(v)=\{(t,1-t):0\leq t\leq1\}$. Suppose now $B_j(N) = [f,1]$ for $j \in N$, where $0 \leq f \leq 1$ (note the only possible beliefs for $B_j(j)$ are $\{0\}$). It is easy to verify that $C_b(v) = \{(t,1-t):f \leq t \leq 1-f\}$ which is non-empty if and only $f \leq 1/2$. We see here the norm-core is contained within the original core and simply excludes allocations that have either player receiving less than $f$.

However, if we consider the beliefs $B_j(N) = [0, 1/4]$ for $j \in N$ (with $B_j(j) = \{0\}$ as before), then we see the norm-core under weak domination is
\[
C_b(v) = \left\{(x_1,x_2) \in \left[0,\frac{1}{4}\right]^2 : x_1 = \frac{1}{4} \: \text{or} \: x_2 = \frac{1}{4}\right\}.
\]
This is the set of points in $V_b(N)$ where either the first or second entry is $1/4$. Any point that has $x_1$ and $x_2$ less than $1/4$ is dominated by the allocation $(1/4,1/4)$ because it strictly improves both players payoff. The original core and the norm-core are disjoint in this example. More generally, this occurs if and only if $C(v)\cap V_b(N)=\varnothing$, which holds in this example because $V_b(N)$ contains no Pareto efficient allocations with respect to the original game $v$.
\end{example}

\begin{example}\label{ex:univ_role-indep_larger}
Now consider the three player $(0,1)$-normalized game such that $v(S) = \frac{2}{3}$ whenever $|S| = 2$. Direct calculation shows that $C(v) = \{(1/3,1/3,1/3)\}$. Consider the universal norm $B_j(S) = [0,1/3]$ for all $S \subseteq N$ and $j \in S$. It is easy to see that the allocation $(1/3,1/3,1/3)$ is contained in the norm-core and thus $C(v) \subseteq C_b(v)$. However, $C_b(v)$ has more allocations. The allocation $(1/3,1/3,1/4)$ is contained within $V_b(N)$ and is unblocked since any coalition with two players must contain a player already receiving their maximum. Conversely, any two players receiving less than $1/3$ can each receive $1/3$ by forming a coalition. In fact, this argument extends to all other players and we have 
\[
C_b(v) = \left\{ x \in \left[0,\frac{1}{3}\right]^3 : \text{ at least two coordinates equal }\frac{1}{3} \right\}.
\]
Thus, $C(v) \subsetneq C_b(v)$. Although every allocation in $C_b(v)\setminus C(v)$ is Pareto dominated by $(1/3,1/3,1/3)$, none is blocked by the grand coalition.

While $C_b(v) = \varnothing$ trivially whenever $V_b(N) = \varnothing$, it may be the case that $C_b(v) = \varnothing$ and $V_b(N) \neq \varnothing$. Retain the beliefs concerning proper coalitions and suppose instead $B_j(N) = [0,1/4]$ for every $j \in N$. We see that $V_b(N) = [0,1/4]^3$, but every allocation in $V_b(N)$ is dominated by an allocation in $V_b(S)$ where $|S| = 2$. Any two players can each receive $1/3$ by forming a coalition which strictly improves their payoff. As a result, $C_b(v) = \varnothing$ while $V_b(N) \neq \varnothing$.
\end{example}

\begin{example}\label{ex:univ_role-indep_smaller}
A slightly less trivial case is where $C_b(v) \subsetneq C(v)$ and $C_b(v) \neq \varnothing$. Consider the $3$ player $(0,1)$-normalized game where $v(S) = 1/3$ whenever $|S| = 2$. Through direct calculation we see 
\[
C(v) = \left\{x\in I(v):x_i\leq\frac23\text{ for all }i\in N\right\}.
\]
Consider universal beliefs $B_j(N) = [1/4,1]$ with all others unrestricted. Clearly, any allocation in $C_b(v)$ must be Pareto efficient. If we consider an allocation that is not Pareto efficient, it would be blocked by a Pareto efficient allocation since all allocations in $V_b(N)$ satisfy $x(N) \leq 1$. Additionally, any allocation that assigns any player less than $1/4$ would be blocked by an allocation offering $1/4$ or more to that player in $V_b(N)$. As a result, we can characterize the norm-core as
\[
C_b(v) = \left\{ x \in I(v) : x_i \geq \frac{1}{4} \text{ for all } i \in N \right\}.
\]
Hence, $C_b(v) \subseteq C(v)$ but $C_b(v) \neq \varnothing$.
\end{example}

\subsection{Universal role-dependent norms}\label{subsec: univ role} 


We now consider the case of universal role-dependent norms where all players agree on what a given player should receive in a given coalition. However, the beliefs regarding different players in a given coalition need not be the same. As before, we have $b_j^i(S)=b_j^k(S)$ for all $i,k\in N$ and $j\in S\subseteq N$, so that $B_j(S)=b_j^i(S)$ for any $i\in N$. However, we now allow $B_j(S)\neq B_k(S)$ for $j,k\in S$. These beliefs may represent norms that assign different entitlements to players according to their contributions, roles, or positions within a coalition. The beliefs remain universal because all players agree on these differences. As in the previous subsection, a player's entitlement may also depend on the coalition to which they belong, so $B_j(S)$ and $B_j(T)$ need not coincide when $j\in S\cap T$.

\UniversalRoleDependent

\begin{example}\label{ex:univ_role_dep_2player}
We begin with the two-player $(0,1)$-normalized game, for which $C(v)=\{(t,1-t):0\leq t\leq1\}$. Suppose $B_j(N)=[f_j,1]$ for $j\in N$, where $0\leq f_j\leq1$ and $f_1\neq f_2$, while $B_j(\{j\})=\{0\}$. In this case, the players agree that each member of the grand coalition should receive a minimum allocation, but the prescribed minimums differ. By the same argument as in the universal case, an allocation in $V_b(N)$ belongs to the norm-core if and only if it distributes the entire worth of the grand coalition. Hence,
\[
C_b(v)=\{(t,1-t):f_1\leq t\leq1-f_2\},
\]
which is non-empty if and only if $f_1+f_2\leq1$. For instance, if $f_1=1/4$ and $f_2=1/2$, the norm-core is a proper subset of $C(v)$, since the beliefs exclude efficient allocations that give either player less than their prescribed minimum.

We can also consider beliefs that impose different maximum allocations on the two players. Suppose $B_1(N)=[0,1/2]$ and $B_2(N)=[0,1/4]$, with $B_j(\{j\})=\{0\}$ as before. The grand coalition's feasible set is $V_b(N)=[0,1/2]\times[0,1/4]$, and direct calculation gives
\[
C_b(v)=\left\{x\in\left[0,\frac12\right]\times\left[0,\frac14\right]:
 x_1=\frac12\ \text{or}\ x_2=\frac14\right\}.
\]
Any allocation where neither player receives their maximum admissible payoff is blocked by an allocation that strictly improves both players. Moreover, any allocation where one player receives their maximum while the other receives less remains unblocked by the allocations in the grand coalition. In this example, the original core and norm-core are disjoint as the norm-core does not contain any Pareto efficient allocations.
\end{example}

\begin{example}\label{ex:Shatter_Player1Belief}
To see that universal role-based beliefs may also enlarge the core, consider the three-player $(0,1)$-normalized game with $v(S)=1/2$ whenever $|S|=2$. We have
\[
C(v)=\left\{x\in I(v): 0\leq x_i\leq\frac12 \: \text{for all }i\in N\right\}.
\]
Suppose $B_j(N)=[0,1]$ for all $j\in N$. For coalition $\{2,3\}$, let $B_2(23)=[0,1/5]$ and $B_3(23)=[0,1/2]$, while for the other two-player coalitions $S$ let $B_j(S)=[0,1/2]$ for each $j\in S$. These beliefs are universal role based since the members of coalition $\{2,3\}$ have different maximum entitlements.

Since the beliefs governing the grand coalition do not exclude any allocation in $C(v)$, every allocation in the original core remains in the norm-core. Moreover, since every belief regarding size 2 coalitions prescribes only maximum entitlements to players and $B_j(N)$ has no maximum below $v(N)$, every allocation must be contained in $I(v)$. In fact, the additional allocations in $C_b(v)$ may have $x_1 > 1/2$ because $\{2,3\}$ may only block it if $x_2 < 1/5$. Thus $C(v) \subsetneq C_b(v)$ and the norm-core is 
\[
C_b(v)=C(v) \cup \left\{x\in I(v):x_1>\frac12,\ x_2\geq\frac15\right\}.
\]
\end{example}

\begin{example}\label{ex:univ_role_dep_disjoint}
The same game also illustrates how universal role based beliefs can produce disjoint, non-empty cores even when the grand coalition distributes its entire worth. Retain the preceding beliefs for all proper coalitions, but suppose now that $B_1(N)=[3/5,1]$ and $B_2(N)=B_3(N)=[1/5,1]$. The only feasible allocation for the grand coalition is $(3/5,1/5,1/5)$, which is unblocked by the previous argument. The norm-core is a single point
\[
C_b(v)=\left\{\left(\frac35,\frac15,\frac15\right)\right\},
\qquad C(v)\cap C_b(v)=\varnothing.
\]
Here, the original core and norm-core are disjoint despite the fact $V_b(N)$ contains Pareto efficient allocations; unlike the two-player example above. Instead, the minimum entitlements for players in the grand coalition and the beliefs on $\{2,3\}$ exclude $C(v)$.
\end{example}

\begin{example}\label{ex:univ_role_dep_smaller}
The norm-core may be a restriction of the original core which can be demonstrated with the following three-player example. Let $v$ again be the $(0,1)$-normalized game with $v(S)=1/2$ whenever $|S|=2$. Suppose $B_1(N)=[1/3,1]$ and $B_2(N)=B_3(N)=[1/4,1]$, while beliefs for proper coalitions are unchanged from the original feasible payoff bounds. Here, the only beliefs players hold are what each player should receive in the grand coalition. Any allocation in the norm-core must be Pareto efficient, otherwise it is blocked by an allocation in $V_b(N)$. Additionally, allocations in the norm-core must give each player at least their minimum entitlement from each $B_j(N)$. We can write the norm-core as
\[
C_b(v) = \left\{x \in I(v): x_1 \geq \frac13, \: x_2 \geq \frac14, \:x_3\geq \frac14\right\},
\]
which is non-empty, for instance, the allocation $(1/2,1/4,1/4) \in C_b(v)$. However, these allocations restrict the original core $C_b(v) \subsetneq C(v)=\left\{x\in I(v): 0\leq x_i\leq\frac12 \: \text{for all }i\in N\right\}$. 
\end{example}

\subsection{Non-universal norms}\label{sec:non-univeral_moral_norms}
We now consider beliefs that are not universal across all players. In this section, we assume that players' awareness of this non-universality does not impact their beliefs, which may constitute strongly held personal convictions that are characteristic of moral norms \citep{Bicchieri17, Harms08, Manstead99, SkitkaEtAl21}. Such norm internalization has been theoretically shown to evolve \citep{Gavrilets17}, and individuals have been shown to be less prone to breaking them even when they observe others doing so \citep{Campbell64}. In Section~\ref{sec:norm_dissonance}, however, we will relax this assumption and study norm erosion.

We begin our discussion with beliefs that remain consistent within each coalition with respect to roles. For every $i\in N$ and $j,k\in S\subseteq N$, we have $b_j^i(S)=b_k^i(S)$, but different players may disagree on the acceptable allocations for members of the same coalition $b_j^i(S) \neq b_j^k(S)$. As a result of this consistency, we have $B_j(S) = B_k(S)$ for every $j,k \in S$. Every player treats every player in a coalition $S \subseteq N$ as equal, however these prescriptions may differ among each player. This allows us to examine potentially conflicting egalitarian ideals and determine how stability is affected.

\NonUniversalNorms

\begin{example}\label{ex:non-univ_larger_norm_core}
We first return to the three-player $(0,1)$-normalized game with $v(S)=1/2$ whenever $|S|=2$. As in Example~\ref{ex:Shatter_Player1Belief}, $C(v)=\{x\in I(v):x_i\leq1/2\text{ for all }i\in N\}$.

Suppose $b_j^1(23)=[0,1/5]$ for $j\in\{2,3\}$, while $b_j^2(23)=b_j^3(23)=[0,1/2]$. For all remaining coalitions with $|S|\geq2$, let $b_j^i(S)=[0,v(S)]$ for every $i\in N$ and $j\in S$. Since player 1 does not belong to $\{2,3\}$,
\[
 B_j(23)=b_j^2(23)\cap b_j^3(23)=[0,1/2],\qquad j\in\{2,3\}.
\]
Thus $C_b(v)=C(v)$. For instance, $\{2,3\}$ can block $(3/5,1/5,1/5)$ by dividing its worth equally, even though player 1 considers $(1/4,1/4)$ unacceptable.

Suppose instead that player 3 holds the restrictive belief. Let $b_j^3(23)=[0,1/5]$ for $j\in\{2,3\}$ and let all other beliefs be unrestricted. Now $B_2(23)=B_3(23)=[0,1/5]$. Since $B_j(N)=[0,1]$ for every $j\in N$, no original core allocation is excluded, and every allocation in the norm-core must belong to $I(v)$. Any imputation with $x_2>1/2$ or $x_3>1/2$ is blocked by the coalition of the remaining two players. If instead $x_1>1/2$, coalition $\{2,3\}$ can block the allocation if and only if both $x_2$ and $x_3$ are less than $1/5$. Consequently,
\[
C_b(v)=C(v)\cup\left\{x\in I(v):x_1>\frac12,\:
\max\{x_2,x_3\}\geq\frac15\right\}.
\]
Thus $C(v)\subsetneq C_b(v)$ since, for instance, $(3/5,1/5,1/5)$ belongs to the norm-core but not the original core. In this case, player 3 objects to every division of the pair's worth that would strictly improve both players' payoffs at $(3/5,1/5,1/5)$. Player 1 consequently benefits from a restriction on a coalition to which they do not belong. Allowing player 1 to enforce the belief in the first case would yield precisely this enlarged norm-core.
\end{example}

\begin{example}\label{ex:non-univ_smaller_norm_core}
We next consider an example in which $\varnothing \neq C_b(v) \subsetneq C(v)$. Consider the same three-player game with $v(S)=1/2$ whenever $|S|=2$. Suppose player 1 prescribes $b_j^1(N)=[1/4,1]$ for every $j\in N$, while players 2 and 3 prescribe $b_j^2(N)=b_j^3(N)=[0,1]$. Let $b_j^i(S)=[0,v(S)]$ for every two-player coalition, $i\in N$, and $j\in S$. We have $B_j(N)=[1/4,1]$ for all $j\in N$.

Every allocation in the norm-core must belong to $I(v)$ since the grand coalition can strictly improve any inefficient admissible allocation. Additionally, the minimum entitlements imply every player receives at least $1/4$. Thus,
\[
C_b(v)=\left\{x\in I(v):x_i\geq\frac14\: \forall i\in N\right\}.
\]
The norm-core is non-empty since $(1/3,1/3,1/3)\in C_b(v)$, but $(1/2,1/2,0)\in C(v)\setminus C_b(v)$, so $C_b(v)\subsetneq C(v)$. Although players 2 and 3 regard allocations giving a player less than $1/4$ as acceptable, these allocations are excluded by the beliefs of player 1.
\end{example}

\begin{example}\label{ex:non-univ_disjoint}
We consider an example in which both the original core and the norm-core are non-empty but disjoint, despite every allocation in the norm-core being Pareto efficient with respect to the original game. The idea is to impose a minimum entitlement in the grand coalition that excludes all allocations in the original core, while restricting the deviations available to proper coalitions.

Consider the three-player $(0,1)$-normalized game with 
$v(12)=4/5$ and $v(13)=v(23)=1/10$. Direct calculation shows that
\[
C(v) = \left\{ x \in I(v) :x_1 \leq \frac{9}{10}, x_2 \leq \frac{9}{10}, x_3 \leq \frac{1}{5} \right\}.
\]
Suppose player 1 believes that every member of the grand coalition should receive at least $1/4$, while players 2 and 3 accept any allocation in $[0,1]$. That is, $b_j^1(N)=[1/4,1]$ and $b_j^2(N)=b_j^3(N)=[0,1]$ for all $j \in N$. Hence $B_j(N)=[1/4,1]$ for every $j \in N$. For coalition $\{1,2\}$, suppose player 1 prescribes $[0,1/3]$ to both members, while players 2 and 3 prescribe $[0,4/5]$, giving $B_j(12)=[0,1/3]$ for $j \in \{1,2\}$. Let $B_j(S)=[0,v(S)]$ for all remaining proper coalitions and $j \in S$, with all players agreeing on these beliefs.

Any allocation in $V_b(N)$ that is not Pareto efficient is blocked by an allocation in $V_b(N)$ that strictly improves every player's payoff. Furthermore, since each player must receive at least $1/4$, the only proper coalition that can potentially block an allocation in $V_b(N)$ is $\{1,2\}$. This occurs if and only if both players receive less than $1/3$, since $(1/3,1/3) \in V_b(12)$. Thus,
\[
C_b(v) = \left\{ x \in I(v) :
x_i \geq \frac{1}{4} \: \forall i \in N, \:
\max\{x_1,x_2\} \geq \frac{1}{3} \right\}.
\]

The norm-core is non-empty since $(1/3,1/3,1/3) \in C_b(v)$, but $C(v) \cap C_b(v)=\varnothing$ since every allocation in the norm-core assigns player 3 at least $1/4$, while every allocation in the original core assigns player 3 at most $1/5$. In the original game, the worth of coalition $\{1,2\}$ limits what player 3 can receive in a stable allocation. However, the beliefs governing this coalition restrict the ability of its members to profit from deviating. As a result, player 3 may receive a greater share of the worth of the grand coalition than would otherwise be possible in a stable allocation, without sacrificing Pareto efficiency.
\end{example}

\begin{example}\label{ex:non-univ_EmptyCore_NonEmptyNormCore}
    Finally, we consider an example in which the original core is empty, but the norm-core is non-empty. Consider the three-player $(0,1)$-normalized game with $v(S)=3/4$ whenever $|S|=2$. Direct calculation shows $C(v) = \varnothing$.

    Suppose $b_2^1(12)=\{0\}$ and $b_1^2(12)=\{0\}$, while all other beliefs are unrestricted. Player 1 believes that player 2 ought to receive nothing in coalition $\{1,2\}$, while player 2 holds the analogous belief about player 1. Player 3 has unrestricted beliefs. Since the grand coalition is unrestricted, any allocation in the norm-core must be Pareto efficient. Player 3 must receive at least $1/2$ since the only proper coalitions with non-zero allocations contain them. As a result, we have 
    \[
    C_b(v)=\left\{x\in I(v):x_1,x_2\leq\frac14\right\}.
    \]
    Clearly, the norm-core is non-empty as $(1/4,1/4,1/2) \in C_b(v)$ despite $C(v) = \varnothing$. The beliefs of player 1 and 2 lead to a non-empty norm-core but also give player 3 considerably more power than them.
\end{example}


\subsection{Norm shattering}\label{sec:norm_dissonance} 



In the previous sections, we assumed that the beliefs of the players remain unchanged despite any potential disagreements. These types of beliefs may be regarded as moral convictions, strongly held personal normative beliefs that are resistant to change. However, in the absence of such moral convictions, a player who observes behavior inconsistent with their normative beliefs may revise or even abandon those beliefs \citep{Bicchieri22, DeutchmanEtAl25}. We wish to analyze how the norm-core changes as a result of one or more players losing their beliefs; we refer to a player losing their belief as the \emph{shattering} of the player's belief. Once the shattering event has occurred, the players play the resulting game and proceed with new negotiations. We assume once a player's belief is shattered it cannot be restored. Our analysis here is primarily qualitative, focusing on changes in beliefs, in contrast to previous literature which has modeled dynamic coalition formation \citep{Arnold02, Grotte76}.

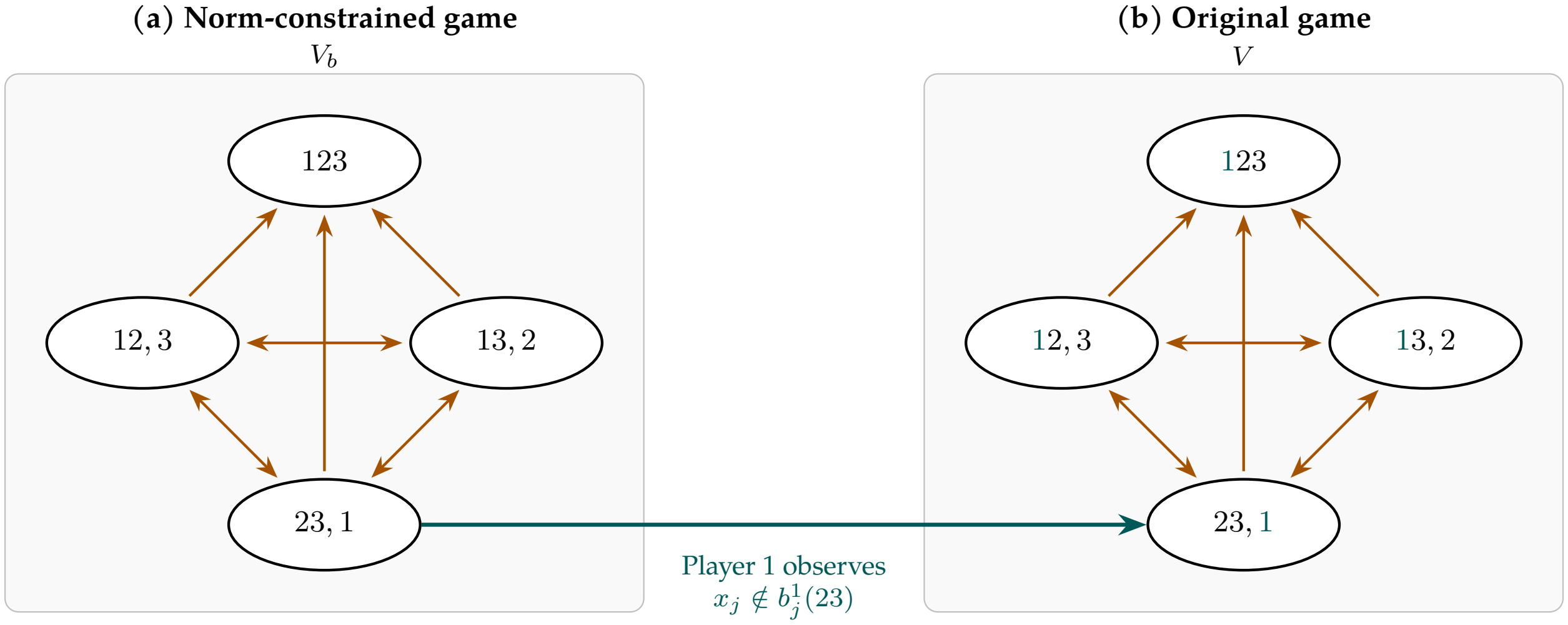
\begin{figure}[ht!]
\centering
\resizebox{\textwidth}{!}{%
\begin{tikzpicture}[
    >=Stealth,
    font=\small,
    coal/.style={
        draw=black,
        ellipse,
        minimum width=2.0cm,
        minimum height=0.95cm,
        align=center,
        fill=white,
        thick
    },
    paneltitle/.style={
        font=\small\bfseries
    },
    panelbox/.style={
        draw=gray!50,
        rounded corners=4pt,
        fill=gray!5,
        inner sep=12pt
    },
    blocking/.style={
        draw=orange!65!black,
        thick,
        ->,
        shorten >=2pt,
        shorten <=2pt
    },
    lab/.style={font=\footnotesize}
]

\node[coal] (L123) at (-4.8,2.8) {$123$};
\node[coal] (L12)  at (-6.7,0.9) {$12,3$};
\node[coal] (L13)  at (-2.9,0.9) {$13,2$};
\node[coal] (L23)  at (-4.8,-1.0) {$23,1$};

\node[coal] (R123) at (4.8,2.8)
    {$\textcolor{teal!70!black}{1}23$};
\node[coal] (R12) at (2.9,0.9)
    {$\textcolor{teal!70!black}{1}2,3$};
\node[coal] (R13) at (6.7,0.9)
    {$\textcolor{teal!70!black}{1}3,2$};
\node[coal] (R23) at (4.8,-1.0)
    {$23,\textcolor{teal!70!black}{1}$};

\begin{scope}[on background layer]
    \node[panelbox, fit=(L123)(L12)(L13)(L23)] (LP) {};
    \node[panelbox, fit=(R123)(R12)(R13)(R23)] (RP) {};
\end{scope}

\node[paneltitle] at ($(LP.north)+(0,0.55)$)
    {(a) Norm-constrained game};
\node[paneltitle] at ($(RP.north)+(0,0.55)$)
    {(b) Original game};

\node[lab] at ($(LP.north)+(0,0.18)$) {$V_b$};
\node[lab] at ($(RP.north)+(0,0.18)$) {$V$};

\draw[blocking,<->] (L23) -- (L12);
\draw[blocking,<->] (L23) -- (L13);
\draw[blocking,<->] (L12) -- (L13);

\draw[blocking] (L12) -- (L123);
\draw[blocking] (L13) -- (L123);
\draw[blocking] (L23) -- (L123);

\draw[blocking,<->] (R23) -- (R12);
\draw[blocking,<->] (R23) -- (R13);
\draw[blocking,<->] (R12) -- (R13);

\draw[blocking] (R12) -- (R123);
\draw[blocking] (R13) -- (R123);
\draw[blocking] (R23) -- (R123);

\draw[->, teal!70!black, very thick]
    (L23.east) -- 
    node[midway, below=5pt, align=center, lab,
         text=teal!70!black]
    {Player 1 observes\\$x_j \notin b^1_j(23)$}
    (R23.west);

\end{tikzpicture}%
}
\caption{Shattering diagram for Example~\ref{ex:Shatter_Player1Belief} where player 1 holds beliefs about both players in coalition $\{2,3\}$. Orange arrows represent blocking relations
within a given belief status, while the teal arrow represents
the shattering of player~1's belief. We omit outgoing orange arrows from any node that admits an unblocked allocation. In (a), beliefs are intact and the norm-core is non-empty because no pairs can block. In (b), all beliefs are shattered and the norm-core is now the core, which is still non-empty.}
\label{fig:belief_flow_chart}
\end{figure}

We again consider $(0,1)$-normalized belief-constrained games $V_b$ where $b$ is an initial collection of beliefs. We start with an initial coalition $S \subseteq N$ and an initial allocation $x$ is chosen from $V_b(S)$, the belief-constrained game. If the initial allocation violates the beliefs of player $i$ regarding player $j$, i.e. there exists $j \in S \subseteq N$ such that $x_j \notin b^i_j(S)$, then the beliefs of player $i$ are shattered.  When the beliefs of player $i$ are shattered, player $i$ loses all beliefs they have regarding every player and every coalition, $b^i_j(S) = [0,v(S)]$ for every $j \in S \subseteq N$. The beliefs of the players that have not been shattered remain intact. After a realization of an allocation, we denote the set of players whose beliefs are shattered as $D \subseteq N$. The resulting collection of beliefs is thus denoted $b\setminus D$, the resulting belief-constrained game as $V_{b \setminus D}$, and the resulting norm-core as $C_{b \setminus D}(v)$. Note, $V_{b \setminus \varnothing} = V_b$ and $V_{b \setminus N} = V$. Since shattering removes restrictions on allocations, it follows $V_{b \setminus D_1}(S) \subseteq V_{b \setminus D_2}(S)$ for every nonempty $S \subseteq N$ whenever $D_1 \subseteq D_2 \subseteq N$. In fact, if these two shattering events affect the grand coalition in the same way, then we can relate their resulting norm-cores.
\begin{proposition}\label{prop:Shatter_core_subset}
    Let $D_1 \subseteq D_2 \subseteq N$. If $V_{b \setminus D_1}(N) = V_{b \setminus D_2}(N)$, then $C_{b \setminus D_2}(v) \subseteq C_{b \setminus D_1}(v)$.
\end{proposition}
\begin{proof}
    Let $x \in C_{b \setminus D_2}$. By hypothesis, $x \in V_{b \setminus D_2}(N) = V_{b \setminus D_1}(N)$. Since there is no $y \in V_{b \setminus D_2}(S)$ for some $S \subseteq N$ such that $y$ blocks $x$ and $V_{b \setminus D_1}(S) \subseteq V_{b \setminus D_2}(S)$, we know $x$ remains unblocked in $V_{b \setminus D_1}$. Thus, $x \in C_{b \setminus D_1}(v)$.
\end{proof}
Note that Proposition~\ref{prop:Shatter_core_subset} is the same as Proposition~\ref{prop:belief_core_subset} translated into terms of shattering. As before, when beliefs regarding the grand coalition are unaffected by shattering but there are more admissible allocations for proper coalitions, the resulting set of stable allocations becomes smaller. This is not necessarily true when $V_{b \setminus D_1}(N) \neq V_{b \setminus D_2}(N)$ and can easily be seen by shattering the beliefs of player 1 in Example~\ref{ex:non-univ_smaller_norm_core}. This results in removal of the minimum entitlements in the grand coalition and enlarges the resulting norm-core. Shattering may restrict or enlarge the resulting norm-core depending on the coalitions the shattered beliefs concern.

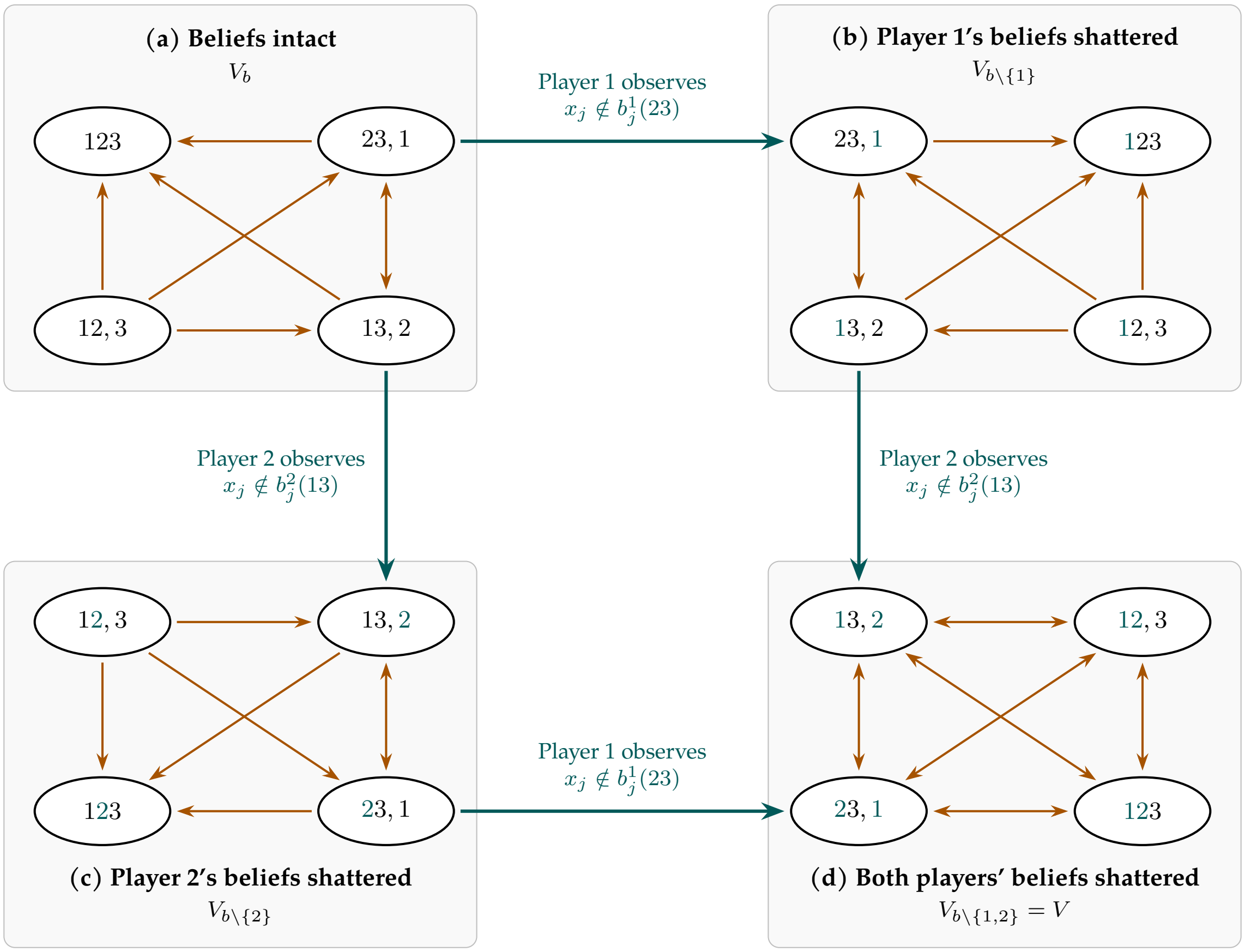
\begin{figure}[!ht]
\centering
\resizebox{.91\textwidth}{!}{%
\begin{tikzpicture}[
    >=Stealth,
    font=\small,
    coal/.style={
        draw=black,
        shape=ellipse,
        minimum width=1.72cm,
        minimum height=0.86cm,
        align=center,
        fill=white,
        thick
    },
    paneltitle/.style={font=\small\bfseries},
    panelbox/.style={
        draw=gray!50,
        rounded corners=4pt,
        fill=gray!5,
        inner sep=0pt
    },
    blocking/.style={
        draw=orange!65!black,
        >={Stealth[length=2.2mm,width=1.5mm]},
        thick,
        ->,
        shorten >=2pt,
        shorten <=2pt
    },
    shatter/.style={
        draw=teal!70!black,
        very thick,
        ->,
        shorten >=2pt,
        shorten <=2pt
    },
    lab/.style={font=\footnotesize}
]

\node[coal] (A12) at (-6.6,1.85) {$12,3$};
\node[coal] (A13) at (-3.0,1.85) {$13,2$};
\node[coal] (A23) at (-3.0,4.25) {$23,1$};
\node[coal] (A123) at (-6.6,4.25) {$123$};

\node[coal] (B12) at (6.6,1.85) {$\textcolor{teal!70!black}{1}2,3$};
\node[coal] (B13) at (3.0,1.85) {$\textcolor{teal!70!black}{1}3,2$};
\node[coal] (B23) at (3.0,4.25) {$23,\textcolor{teal!70!black}{1}$};
\node[coal] (B123) at (6.6,4.25) {$\textcolor{teal!70!black}{1}23$};

\node[coal] (C12) at (-6.6,-1.85) {$1\textcolor{teal!70!black}{2},3$};
\node[coal] (C13) at (-3.0,-1.85) {$13,\textcolor{teal!70!black}{2}$};
\node[coal] (C23) at (-3.0,-4.25) {$\textcolor{teal!70!black}{2}3,1$};
\node[coal] (C123) at (-6.6,-4.25) {$1\textcolor{teal!70!black}{2}3$};

\node[coal] (D12) at (6.6,-1.85) {$\textcolor{teal!70!black}{1}\textcolor{teal!70!black}{2},3$};
\node[coal] (D13) at (3.0,-1.85) {$\textcolor{teal!70!black}{1}3,\textcolor{teal!70!black}{2}$};
\node[coal] (D23) at (3.0,-4.25) {$\textcolor{teal!70!black}{2}3,\textcolor{teal!70!black}{1}$};
\node[coal] (D123) at (6.6,-4.25) {$\textcolor{teal!70!black}{1}\textcolor{teal!70!black}{2}3$};

\begin{scope}[on background layer]
    \draw[panelbox] (-7.85,1.08) rectangle (-1.85,5.98);
    \draw[panelbox] (1.85,1.08) rectangle (7.85,5.98);
    \draw[panelbox] (-7.85,-5.98) rectangle (-1.85,-1.08);
    \draw[panelbox] (1.85,-5.98) rectangle (7.85,-1.08);
\end{scope}

\node[paneltitle] at (-4.85,5.55) {(a) Beliefs intact};
\node[paneltitle] at (4.85,5.55) {(b) Player 1's beliefs shattered};
\node[lab] at (-4.85,5.12) {$V_b$};
\node[lab] at (4.85,5.12) {$V_{b\setminus\{1\}}$};
\node[paneltitle] at (-4.85,-5.12) {(c) Player 2's beliefs shattered};
\node[paneltitle] at (4.85,-5.12) {(d) Both players' beliefs shattered};
\node[lab] at (-4.85,-5.55) {$V_{b\setminus\{2\}}$};
\node[lab] at (4.85,-5.55) {$V_{b\setminus\{1,2\}}=V$};

\foreach \P in {A,B,C}{
    \draw[blocking] (\P12) -- (\P13);
    \draw[blocking] (\P12) -- (\P23);
    \draw[blocking] (\P12) -- (\P123);
    \draw[blocking,<->] (\P13) -- (\P23);
    \draw[blocking] (\P13) -- (\P123);
    \draw[blocking] (\P23) -- (\P123);
}
\draw[blocking,<->] (D12) -- (D13);
\draw[blocking,<->] (D12) -- (D23);
\draw[blocking,<->] (D13) -- (D23);
\draw[blocking,<->] (D12) -- (D123);
\draw[blocking,<->] (D13) -- (D123);
\draw[blocking,<->] (D23) -- (D123);

\draw[shatter] (A23.east) -- (B23.west);
\draw[shatter] (C23.east) -- (D23.west);
\draw[shatter] (A13.south) -- (C13.north);
\draw[shatter] (B13.south) -- (D13.north);
\foreach \y in {4.25,-4.25}{
    \node[lab,align=center,text=teal!70!black,above=2pt] at (0,\y) {Player 1 observes\\$x_j \notin b^1_j(23)$};
}
\node[lab,align=center,text=teal!70!black,left=4pt] at (-3,0) {Player 2 observes\\$x_j \notin b^2_j(13)$};
\node[lab,align=center,text=teal!70!black,right=4pt] at (3,0) {Player 2 observes\\$x_j \notin b^2_j(13)$};
\end{tikzpicture}%
}
\caption{Shattering diagram for Example~\ref{ex:shatter}, in which players 1 and 2 hold additional beliefs about $\{2,3\}$ and $\{1,3\}$, respectively. Orange arrows indicate possible blocking between distinct coalition structures, given the belief status. We omit outgoing orange arrows from any node that admits an unblocked allocation. In (a)--(c), coalition $\{1,2\}$ cannot strictly improve both members' payoffs, and the norm-core is non-empty. In (d), all beliefs are shattered and the norm-core is now the core, which is empty because all pairs can block. The two observations indicated by the teal arrows may occur in either order. The beliefs of player 1 and 2 may be shattered in either order sequentially, but they cannot be simultaneously.}
\label{fig:belief_flow_chart_three}
\end{figure}

\begin{example}\label{ex:shatter}
    Consider the game and beliefs as in Example~\ref{ex:non-univ_EmptyCore_NonEmptyNormCore} with additional beliefs $b^1_j(23)=[0,1/5]$ for $j\in\{2,3\}$ and $b^2_j(13)=[0,1/5]$ for $j\in\{1,3\}$. Now, players 1 and 2 have beliefs about all pairs. An equal division of $3/4$ in $\{2,3\}$ shatters player 1's beliefs, while an equal division in $\{1,3\}$ shatters player 2's beliefs. After either observation alone, one member of $\{1,2\}$ can only receive zero, so the norm-core remains unchanged. However, once both observations have occurred, the game returns to $V$ whose core is empty.
\end{example}

To illustrate the possible consequences of shattering, we consider an initial coalition structure (a partition of $N$) and evaluate possible negotiation pathways given varying degrees of shattering. Two three-player examples are outlined in Figures~\ref{fig:belief_flow_chart} and~\ref{fig:belief_flow_chart_three} where only player 1 has restricted beliefs regarding coalition $\{2,3\}$ and only players 1 and 2 have restricted beliefs regarding pairs respectively. Note that set brackets are omitted, e.g. node $23,1$ represents $\{\{2,3\},\{1\}\}$. The former has two possible states, the state with the beliefs of player 1 and the state without the beliefs of player 1. The latter has four possible states, one state with the beliefs of both players 1 and 2, two states with the beliefs of only one of the two players, and one state without the beliefs of both players. Transitions from states are teal arrows labeled with the respective shattering of beliefs of the player. Within each state, an orange arrow leaves a node and enters a new node if the allocation from the initial node is blocked by the new node. If a node contains an unblocked allocation, there is no outgoing orange arrow from that node.

\section{Discussion}\label{sec:Discussion}
Social norms are largely modeled without considering coalitions and yet they underpin crucial elements of social situations, including resource allocation, collective action, and conflict resolution. Cooperative game theory provides a framework for analyzing situations of this nature. Each coalition of players is assigned a value, and more generally, each player in a coalition has payoffs that are deemed acceptable. Our model proposes that social norms are individuals' beliefs that govern these acceptable allocations. The proposed framework is general enough to incorporate a variety of types of social norms as well as norm erosion. 

Unlike non-cooperative game theory, the well accepted notion of stability, the core, does not always exist. Despite this, social norms may induce stable solutions by excluding allocations that block a stable solution from occurring without norms. Moreover, under our framework, social norms may restrict, expand or lead to strictly different stable solutions depending on the nature of players' beliefs and the game they initially face. Norms may restrict or expand stable solutions. They may also lead to strictly different stable solutions by both restricting and expanding stable solutions simultaneously.

We also explored the effects of norm erosion through social dissonance. Given an initial coalition structure and an initial allocation, beliefs can be lost, and coalitions can change through a dynamical process of norm shattering and blocking. Shattering may occur to varying degrees depending on how many players have restrictions, how restrictive they are, and how many players lose their beliefs. On one end, there may be no shattering, while on the other, the beliefs of every player are lost through a chain of shattering. While norm erosion has been studied in the context non-cooperative game theory \citep{Calabuig16}, the shattering dynamic provides a process for it in our theoretical framework.

In \citep{Bicchieri06}, Bicchieri argues that an individual's preference for conforming to a social norm is contingent upon their empirical and normative expectation. In our model, several classes of norms consider only the personal normative beliefs of players and assume that their enforcement is independent of these expectations. However, these expectations are relevant to norm erosion \citep{Bicchieri22}. We consider the more extreme case of players abandoning all of their beliefs when these expectations are violated. Even with this assumption, the erosion of a norm need not immediately affect the stability of an allocation, as shown in Example~\ref{ex:shatter} and Figure~\ref{fig:belief_flow_chart_three}.

Bicchieri also distinguishes between conventions and norms. Conventions select from equilibria in coordination games, while norms transform mixed-motive games into coordination games. Since the games are non-cooperative, an equilibrium is always guaranteed to exist. In our model, an equilibrium (allocations in the core) may not always exist. We propose an interpretation of our framework in the language of Bicchieri's model. Conventions select a stable allocation from a game with a non-empty core, while norms transform a game with an empty core into a belief-constrained game with a non-empty norm core. One issue with this interpretation, however, is coordination and mixed-motive games are classified in terms of the strategies players choose, which does not translate as clearly for cooperative games. 

There are several limitations of this study. Although coalition formation has been studied in the literature \citep{Arnold02, Grotte76, Mesterson-Gibbons10}, we only model the endogenous loss of norms and have not fully specified the updating process. Norms can, of course, emerge and change through endogenous processes as well as exogenous events such as elections \citep{Bursztyn20}. Regarding the updating process, the shattering diagrams only propose possible pathways of negotiation and loss of beliefs possibly toward a stable allocation within the core. Additionally, we have assumed that if an initial allocation violates an individual's belief, then all beliefs are lost. Alternatively, players could update their belief only to account for the dissonance they face. For instance, suppose $b^i_j(S) = [l_j,u_j]$ and the initial allocation prescribes $x_j = u_j + \varepsilon$, then player $i$ updates their belief to $b^i_j(S) = [l_j, u_j+\varepsilon]$ and similarly for lower bound. However, this process is only clear for such interval beliefs.


\section{AI Acknowledgment}
The authors conceived and developed the model and created an initial draft without the use of AI tools. After the initial draft, AI tools were used to aid in the completion of this work. The authors utilized OpenAI’s ChatGPT 6.2 and 6.3 as a research assistant to develop Theorems~\ref{thm:three_convex} and~\ref{thm:three_superadditive}. They were also utilized to refine the Examples, Propositions, and Figures and helped make minor adjustments to wording throughout. The authors have verified all output used from AI and accept full responsibility for the paper’s mathematical correctness.

\bibliographystyle{plainnat}
\bibliography{bib}

\appendix
\section{Cooperative game theory details}\label{app:cooperative_game_theory}

Here we summarize cooperative game theory formulations. We begin with transferable utility. A transferable utility (TU) \emph{game} $G$ is a pair $(N,v)$ where $v: 2^N\to \R$ is the \emph{characteristic function}, we omit set brackets and commas for elements in the domain of $v$.
We will oftentimes interchange referring to a game by either $G$ or $v$ depending on context since any game $G$ is uniquely determined by $v$ given a fixed $N$.
We say $v$ is
\begin{itemize}
    \item \emph{essential} if $v(N) > \sum_{i \in N}v(i)$ and \emph{inessential} if $v(N) \leq \sum_{i \in N}v(i)$.
    \item \emph{superadditive}, if for all $S,T \subseteq N$ with $S \cap T = \varnothing$ we have $v(S \cup T) \geq v(S) + v(T)$.
    \item \emph{convex}, if for all $S, T \subseteq N$ we have $v(S \cup T) + v(S \cap T) \geq v(S) + v(T)$, equivalently: if $S \subset T$ and $i \notin T$, then $v(T \cup \{i\}) - v(T) \geq v(S \cup \{i\}) - v(S)$.
    \item \emph{$(0,1)$-normalized} if $v(i) = 0$ for all $i \in N$ and $v(N) = 1$.
\end{itemize}
Recall that an \emph{imputation} is a $x \in \mathbb{R}^N$ such that $x_i \geq v(i)$ for all $i \in N$ (individually rational) and $x(N) = v(N)$ (Pareto efficient), denote the space of imputations as $I(v)$.
Let $x,y \in I(v)$, we say $x \dom_{S} y$ if there exists $S \subseteq N$ such that for all $i \in S$ we have $x_i > y_i$ and $x(S) \leq v(S)$.
Recall that the \emph{core}, denoted $C(v)$, is defined in two equivalent ways.
The first is the set of imputations such that $x(S) \geq v(S)$ for all $S \subseteq N$.
The second is $x \in C(v)$ if and only if there does not exist $y \in I(v)$ and $S \subseteq N$ such that $y \dom_S x$.

Next, we consider non-transferable utulity. A non-transferable utility (NTU) game is a pair $(N,V)$ where $N = \{1, \ldots , n\}$ and for each $S \subseteq N$ we have $V(S) \subseteq \mathbb{R}^N$. For a non-empty $S \subseteq N$ it is typically assumed $V(S) \subseteq \mathbb{R}^N$ is non-empty. 
If $v$ is a TU game, then the NTU game $V$ corresponding to $v$ is defined by 
\[
V(S) = \{x \in \mathbb{R}^S : x(S) \leq v(S)\}.
\]
The core of an NTU game is denoted $C(V)$ and is defined as 
\[
    C(V) = \{x \in V(N) : \nexists \varnothing \neq S \subseteq N, y \in V(S) \: \text{such that} \: y_i > x_i \: \text{for all} \: i \in S\}.
\]

\end{document}